\PassOptionsToPackage{unicode}{hyperref}
\PassOptionsToPackage{hyphens}{url}
\PassOptionsToPackage{dvipsnames,svgnames,x11names}{xcolor}
\documentclass[11pt,a4paper]{article}
\usepackage[margin=2.5cm]{geometry}
\usepackage{amsmath,amssymb}
\usepackage{lmodern}
\usepackage{iftex}
\ifPDFTeX
  \usepackage[T1]{fontenc}
  \usepackage[utf8]{inputenc}
  \usepackage{textcomp} % provide euro and other symbols
\else % if luatex or xetex
  \usepackage{unicode-math}
  \defaultfontfeatures{Scale=MatchLowercase}
  \defaultfontfeatures[\rmfamily]{Ligatures=TeX,Scale=1}
\fi
\IfFileExists{upquote.sty}{\usepackage{upquote}}{}
\IfFileExists{microtype.sty}{% use microtype if available
  \usepackage[]{microtype}
  \UseMicrotypeSet[protrusion]{basicmath} % disable protrusion for tt fonts
}{}
\makeatletter
\@ifundefined{KOMAClassName}{% if non-KOMA class
  \IfFileExists{parskip.sty}{%
    \usepackage{parskip}
  }{% else
    \setlength{\parindent}{0pt}
    \setlength{\parskip}{6pt plus 2pt minus 1pt}}
}{% if KOMA class
  \KOMAoptions{parskip=half}}
\makeatother
\usepackage{xcolor}
\usepackage{color}
\usepackage{fancyvrb}

\DefineVerbatimEnvironment{Highlighting}{Verbatim}{commandchars=\\\{\}}
\newenvironment{Shaded}{}{}

\newcommand{\CommentTok}[1]{\textcolor[rgb]{0.38,0.63,0.69}{\textit{#1}}}

\newcommand{\ControlFlowTok}[1]{\textcolor[rgb]{0.00,0.44,0.13}{\textbf{#1}}}

\newcommand{\DecValTok}[1]{\textcolor[rgb]{0.25,0.63,0.44}{#1}}

\newcommand{\FloatTok}[1]{\textcolor[rgb]{0.25,0.63,0.44}{#1}}

\newcommand{\ImportTok}[1]{\textcolor[rgb]{0.00,0.50,0.00}{\textbf{#1}}}

\newcommand{\KeywordTok}[1]{\textcolor[rgb]{0.00,0.44,0.13}{\textbf{#1}}}
\newcommand{\NormalTok}[1]{#1}
\newcommand{\OperatorTok}[1]{\textcolor[rgb]{0.40,0.40,0.40}{#1}}

\newcommand{\StringTok}[1]{\textcolor[rgb]{0.25,0.44,0.63}{#1}}

\usepackage{longtable,booktabs,array}
\usepackage{calc} % for calculating minipage widths
\usepackage{etoolbox}
\makeatletter
\patchcmd\longtable{\par}{\if@noskipsec\mbox{}\fi\par}{}{}
\makeatother
\IfFileExists{footnotehyper.sty}{\usepackage{footnotehyper}}{\usepackage{footnote}}
\makesavenoteenv{longtable}
\NewDocumentCommand\citeproctext{}{}
\NewDocumentCommand\citeproc{mm}{%
  \begingroup\def\citeproctext{#2}\cite{#1}\endgroup}
\makeatletter
 \let\@cite@ofmt\@firstofone
 \def\@biblabel#1{}
 \def\@cite#1#2{{#1\if@tempswa , #2\fi}}
\makeatother
\newlength{\cslhangindent}
\newlength{\csllabelwidth}
\newenvironment{CSLReferences}[2] % #1 hanging-indent, #2 entry-spacing
 {\begin{list}{}{%
  \setlength{\itemindent}{0pt}
  \setlength{\leftmargin}{0pt}
  \setlength{\parsep}{0pt}
  \ifodd #1
   \setlength{\leftmargin}{\cslhangindent}
   \setlength{\itemindent}{-1\cslhangindent}
  \fi
  \setlength{\itemsep}{#2\baselineskip}}}
 {\end{list}}
\usepackage{calc}

\ifLuaTeX
\usepackage[bidi=basic]{babel}
\else
\usepackage[bidi=default]{babel}
\fi
\babelprovide[main,import]{american}
\def\languageshorthands#1{}
\ifLuaTeX
  \usepackage{selnolig}  % disable illegal ligatures
\fi
\IfFileExists{bookmark.sty}{\usepackage{bookmark}}{\usepackage{hyperref}}
\IfFileExists{xurl.sty}{\usepackage{xurl}}{} % add URL line breaks if available
\hypersetup{
  pdftitle={cp2k-rs: Easy, idiomatic Rust and Python access to CP2K and
its electronic-structure quantities},
  pdfauthor={Nils Holle, Riccardo Mazzarello, Thomas D. Kühne, Martin
Salinga},
  pdflang={en-US},
  colorlinks=true,
  linkcolor={Maroon},
  filecolor={Maroon},
  citecolor={Blue},
  urlcolor={Blue},
  pdfcreator={LaTeX via pandoc}}

\title{cp2k-rs: Easy, idiomatic Rust and Python access to CP2K and its
electronic-structure quantities}

\definecolor{c53baa1}{RGB}{83,186,161}
\definecolor{c202826}{RGB}{32,40,38}

\usepackage[affil-it]{authblk}
\usepackage{orcidlink}
\author[1%
  \ensuremath\mathparagraph]{Nils Holle%
    \,\orcidlink{0000-0001-9830-6881}\,%
    }
\author[2%
  ]{Riccardo Mazzarello%
    \,\orcidlink{0000-0003-2319-375X}\,%
    }
\author[3%
  ]{Thomas D. Kühne%
    \,\orcidlink{0000-0001-5471-2407}\,%
    }
\author[1%
  ]{Martin Salinga%
    \,\orcidlink{0000-0002-2228-6244}\,%
    }

\affil[1]{Institute of Materials Physics, University of Münster,
Münster, Germany%
  }
\affil[2]{Department of Physics, Sapienza University of Rome, Rome,
Italy%
  }
\affil[3]{Center for Advanced Systems Understanding (CASUS),
Helmholtz-Zentrum Dresden-Rossendorf, Görlitz, Germany%
  }
\affil[$\mathparagraph$]{Corresponding author: nils.holle@uni-muenster.de%
}
\date{27 October 2026}

\begin{document}
\maketitle

\section{Summary}\label{summary}

CP2K is a widely used open-source package for atomistic simulation,
ranging from density functional theory and post-Hartree--Fock methods to
tight binding, classical force fields and QM/MM
(\citeproc{ref-iannuzziCP2KMadeSimple2025}{Iannuzzi et al., 2026};
\citeproc{ref-kuhneCP2KElectronicStructure2020}{Kühne et al., 2020};
\citeproc{ref-vandevondeleQuickstepFastAccurate2005}{VandeVondele et
al., 2005}). However, this breadth comes with demanding installation and
usage, in particular for newcomers. Here, we present \texttt{cp2k-rs}, a
safe, native Rust interface to CP2K together with Python bindings built
with PyO3 (\citeproc{ref-pyo3}{The PyO3 Project and Contributors, 2024})
and an Atomic Simulation Environment (ASE) calculator
(\citeproc{ref-larsenASE2017}{Larsen, Mortensen, et al., 2017}). It
installs through a single \texttt{pip} command, fetches a pre-built,
self-contained worker binary on first use, and requires only a minimal
set of system libraries. As CP2K runs in this separate worker, its
failures become typed errors in the calling program.

Beyond energies, forces, and the stress tensor, \texttt{cp2k-rs} exposes
derived electronic-structure quantities: the electron density,
molecular-orbital coefficients, HOMO--LUMO gaps, atomic charges, and the
atomic-orbital overlap and Kohn--Sham matrices, at \(\Gamma\) and at
arbitrary k-points. It thus lowers the entry barrier for newcomers while
giving experienced users a scriptable route to quantities that would
otherwise require modifying CP2K itself.

\section{Statement of need}\label{statement-of-need}

CP2K is most directly controlled through text input files or through its
C interface, \texttt{libcp2k}. Both routes present several obstacles.

The first is installation. Compiling or obtaining a working CP2K
together with a performant BLAS, LAPACK, FFTW, and ScaLAPACK stack is
often the most demanding step, especially on shared
high-performance-computing systems, in continuous integration, or for
newcomers. \texttt{cp2k-rs} compiles CP2K and these dependencies from
source and links them statically into a relocatable worker; users
install the Python front end from PyPI with a single command and the
matching worker is fetched automatically on first use.

The second is the programming interface. Controlling CP2K from Python
has conventionally required generating input files and parsing text
output, and only recently have direct bindings to \texttt{libcp2k}
appeared in CP2K itself (see below). \texttt{cp2k-rs} is built on a
memory-safe Rust API whose type system enforces part of the interface
contract (\citeproc{ref-jungRustBelt2018}{Jung et al., 2018}): a force
environment cannot be shared between threads, it is released
automatically when it goes out of scope, and every call that can fail
returns a typed \texttt{Result}. Rules that a C or Python interface can
only state in its documentation are thus checked by the compiler. This
is increasingly relevant as more scientific code is written with the
help of AI coding tools, for which the compiler is a deterministic check
alongside the test suite. Building on this layer, Python bindings return
NumPy arrays and run MPI-parallel calculations from ordinary scripts,
without \texttt{mpi4py} and without invoking an MPI launcher. Its ASE
calculator integrates CP2K into established workflows, from geometry
optimisation and molecular dynamics to training machine-learning
interatomic potentials, while direct access to the derived properties
supports analyses such as band structures, densities of states, and
charge distributions.

The third is error handling. Most \texttt{libcp2k} functions call
\texttt{MPI\_ABORT} on failure, which terminates any program that embeds
CP2K. The \texttt{cp2k-rs} worker contains these aborts and converts
them into typed errors parsed from CP2K's diagnostic output; only the
in-process Rust \texttt{ForceEnv}, intended for programs that manage
CP2K themselves, remains subject to them.

Together these properties suit \texttt{cp2k-rs} to high-throughput
density functional theory calculations, \emph{ab initio} molecular
dynamics, and the generation of consistent training data for
machine-learning interatomic potentials. The simplified installation
also makes CP2K more accessible in teaching.

\section{State of the field}\label{state-of-the-field}

Several established tools connect CP2K to higher-level workflows. ASE
provides a CP2K calculator that communicates with the
\texttt{cp2k\_shell} process over a text pipe; the original
\texttt{pycp2k} (up to version 0.2.2) (\citeproc{ref-pycp2k}{Himanen,
2022}) represents the CP2K input tree as Python objects;
\texttt{AiiDA-CP2K} (\citeproc{ref-aiidacp2k2021}{The AiiDA team, 2021})
adds provenance tracking and campaign management through a
database-and-daemon infrastructure; and \texttt{i-PI}
(\citeproc{ref-ipi2014}{Kapil et al., 2019}) provides a general
socket-based driver well suited to advanced molecular dynamics. All four
control a separately installed CP2K executable through input files, a
text pipe, or a socket. Since September 2026, CP2K's development version
also contains official Python bindings (\citeproc{ref-cp2kpython}{The
CP2K Developers Group, 2026}), which call the \texttt{libcp2k} C
interface through \texttt{ctypes}. They are to be released as
\texttt{pycp2k} 0.3.0, a new API under the former package name, imported
as \texttt{cp2k}. They provide an ASE calculator, adapters for OpenMM
and LAMMPS, and reuse the force environment between steps. By default
CP2K runs in process, and an abort terminates the Python interpreter; in
the optional socket mode, CP2K runs as a separately launched server, and
its failures become exceptions in the client. By design, the bindings
leave the native installation to the user, who supplies a shared
\texttt{libcp2k} with all its dependencies, and they expose what the C
interface offers: energies, forces, stress, and the SCF convergence
status.

\texttt{cp2k-rs} complements these efforts with a combination that none
of them offers (Table 1): a complete CP2K installed with \texttt{pip},
electronic-structure quantities beyond the C interface, obtained through
additional Fortran entry points, and MPI parallelism from an ordinary
script. Fault isolation is part of this default rather than an optional
server mode. These requirements exceed the scope of a minimal binding
and are therefore addressed in a separate project rather than as an
extension of CP2K's own bindings. The Rust layer additionally serves
applications written in Rust. Together with the analysis library
\texttt{fastatomstruct}
(\citeproc{ref-holleFastatomstructHighPerformanceLibrary2025}{Holle et
al., 2025}), it forms a Rust-based ecosystem for atomistic simulation
workflows.

\newpage
\begingroup\footnotesize\setlength{\tabcolsep}{3pt}\renewcommand{\arraystretch}{1.3}

\begin{longtable}[]{@{}
  >{\raggedright\arraybackslash}p{(\linewidth - 12\tabcolsep) * \real{0.14}}
  >{\raggedright\arraybackslash}p{(\linewidth - 12\tabcolsep) * \real{0.17}}
  >{\raggedright\arraybackslash}p{(\linewidth - 12\tabcolsep) * \real{0.15}}
  >{\raggedright\arraybackslash}p{(\linewidth - 12\tabcolsep) * \real{0.13}}
  >{\raggedright\arraybackslash}p{(\linewidth - 12\tabcolsep) * \real{0.15}}
  >{\raggedright\arraybackslash}p{(\linewidth - 12\tabcolsep) * \real{0.11}}
  >{\raggedright\arraybackslash}p{(\linewidth - 12\tabcolsep) * \real{0.15}}@{}}
\caption{Approaches to controlling CP2K from other
programs.}\tabularnewline
\toprule\noalign{}
\begin{minipage}[b]{\linewidth}\raggedright
Tool
\end{minipage} & \begin{minipage}[b]{\linewidth}\raggedright
Coupling to CP2K
\end{minipage} & \begin{minipage}[b]{\linewidth}\raggedright
Interfaces
\end{minipage} & \begin{minipage}[b]{\linewidth}\raggedright
CP2K installation
\end{minipage} & \begin{minipage}[b]{\linewidth}\raggedright
On CP2K abort
\end{minipage} & \begin{minipage}[b]{\linewidth}\raggedright
MPI
\end{minipage} & \begin{minipage}[b]{\linewidth}\raggedright
Results
\end{minipage} \\
\midrule\noalign{}
\endfirsthead
\toprule\noalign{}
\begin{minipage}[b]{\linewidth}\raggedright
Tool
\end{minipage} & \begin{minipage}[b]{\linewidth}\raggedright
Coupling to CP2K
\end{minipage} & \begin{minipage}[b]{\linewidth}\raggedright
Interfaces
\end{minipage} & \begin{minipage}[b]{\linewidth}\raggedright
CP2K installation
\end{minipage} & \begin{minipage}[b]{\linewidth}\raggedright
On CP2K abort
\end{minipage} & \begin{minipage}[b]{\linewidth}\raggedright
MPI
\end{minipage} & \begin{minipage}[b]{\linewidth}\raggedright
Results
\end{minipage} \\
\midrule\noalign{}
\endhead
\bottomrule\noalign{}
\endlastfoot
ASE calculator & \texttt{cp2k\_shell} subprocess, text pipe & ASE &
user-provided & subprocess ends & launch command & energy, forces,
stress \\
\texttt{pycp2k} \(\leq\) 0.2.2 & input files, executable & Python &
user-provided & run ends & launch command & output files \\
\texttt{AiiDA-CP2K} & input files, scheduler jobs & AiiDA &
user-provided & job fails & scheduler & parsed output \\
\texttt{i-PI} & socket driver & i-PI & user-provided & client ends &
launch command & energy, forces, virial \\
\texttt{pycp2k} \(\geq\) 0.3.0 & \texttt{libcp2k} via \texttt{ctypes},
in process or as socket server & Python, ASE, OpenMM, LAMMPS, AiiDA &
user-built shared library & interpreter ends; exception in client with
server & \texttt{mpi4py} and launcher & energy, forces, stress, SCF
status \\
\texttt{cp2k-rs} (this work) & \texttt{libcp2k} and extensions, via a
worker process & Rust, Python, ASE, fastatomstruct & \texttt{pip},
pre-built static worker & typed error & \texttt{nproc} argument &
additionally density, MOs, charges, \(S\) and \(H\) at \(\Gamma\) and
k-points \\
\end{longtable}
\endgroup

\section{Software design}\label{software-design}

At its core, a safe Rust wrapper (\texttt{ForceEnv}) over the
\texttt{libcp2k} foreign function interface (FFI) manages unit
conventions and scans CP2K's output for abort patterns to recover
structured errors. The Python bindings run CP2K in a dedicated MPI
worker process: rank 0 maintains a Unix-domain socket to the front end.
The same client and typed protocol are part of the public Rust API;
\texttt{fastatomstruct} uses them to control CP2K from Rust and to
restart the worker after an abort. Commands are broadcast to the
remaining ranks with \texttt{MPI\_Bcast}, and a versioned
\texttt{bincode} protocol with a start-up handshake guards against
mismatched builds. Large arrays pass through shared memory, dense or in
sparse CSR form. An ordinary Python script can thus run a fully
MPI-parallel calculation without \texttt{mpi4py}. With the scheduler's
launcher (for example \texttt{srun}) the worker spans several nodes. The
ASE calculator's typed settings, geometry-aware force-environment reuse,
and unit conversion are likewise implemented in Rust.

\texttt{cp2k-rs} does not modify CP2K. Each release builds one pinned,
unmodified CP2K commit (currently from the 2026.2 release branch) and
links a separate Fortran module that reads the additional quantities
from CP2K's internal data structures. As these structures are not a
stable interface, a nightly build against CP2K's development branch
detects incompatibilities before a release, and we intend to propose the
entry points for inclusion in the official C interface.
\texttt{cp2k\_rs.versions()} reports the CP2K release and commit inside
the worker, so that users can cite the version that produced the
results.

Because the worker can also act as the \texttt{cp2k} executable, CP2K's
own regression suite tests exactly the distributed binary. With two MPI
ranks per test, the default worker passes 5208 of the 5271 tests. Of the
rest, 59 require the \texttt{skala} variant, three agree with the
reference to a relative \(10^{-12}\) instead of the stricter tolerance,
and one requires CP2K's optional spglib support, which the worker does
not enable. The interface itself is covered by Rust and Python test
suites: without CP2K, they test the protocol, error classification and
unit conversion. Against the real library, they check energies, forces
and derived quantities, the agreement of dense and sparse transfers, the
error paths, and \(C^\dagger S C = I\) and
\(C^\dagger H C = \mathrm{diag}(\varepsilon)\) at a k-point away from
\(\Gamma\). Ten MD steps of CP2K's 64-molecule water benchmark on 32
ranks of an Intel Xeon Gold 6140 node take 48.6~s, against 49.8~s and
47.6~s for the generic and the Cascade Lake builds of the official CP2K
2026.2 container images.

Each native dependency is compiled and statically linked by its own
small build crate (Table 2), which keeps the build modular and the
linked feature set easy to extend. In the default worker the C++, GCC
Fortran and OpenMP runtimes are static too, so the compute engine
depends at runtime only on the C standard library, the GCC unwinder
distributed with it, and the host's MPI library. Pre-built workers are
provided for Linux on x86-64 with glibc 2.28 or newer, in an AVX2 and an
AVX-512 build chosen automatically for the CPU, and require Open MPI 4
or 5; MPICH-based implementations such as Intel MPI or Cray MPICH are
not supported. On clusters whose compute nodes have no network access,
\texttt{python\ -m\ cp2k\_rs\ download} fetches the worker in advance on
a login node, into a cache that can be relocated or replaced by a shared
copy. Each wheel embeds the SHA-256 digest of every worker and verifies
a download against it before extraction.

Optional GPU workers for CUDA 12, CUDA 13 and ROCm add GPU backends for
CP2K, DBCSR and SIRIUS --- and, for CUDA, ELPA and the Libxc kernels. An
optional \texttt{skala} variant links libtorch, resolved from the user's
PyTorch installation, so that GauXC can evaluate machine-learned
exchange--correlation functionals (\citeproc{ref-luiseSkala2025}{Luise
et al., 2025}). \texttt{cp2k-rs} itself is licensed under the
GPL-2.0-or-later; as several linked libraries are licensed under the
LGPL-3.0 or Apache-2.0, the distributed worker is a combined work under
the GPL-3.0. Table 2 lists the cited libraries; the \texttt{NOTICE} file
shipped with every wheel lists all of them with version, license and
source, next to the license texts.

\begin{longtable}[]{@{}
  >{\raggedright\arraybackslash}p{(\linewidth - 2\tabcolsep) * \real{0.3667}}
  >{\raggedright\arraybackslash}p{(\linewidth - 2\tabcolsep) * \real{0.6333}}@{}}
\caption{Main statically linked dependencies, grouped by
role.}\tabularnewline
\toprule\noalign{}
\begin{minipage}[b]{\linewidth}\raggedright
Libraries
\end{minipage} & \begin{minipage}[b]{\linewidth}\raggedright
Role in \texttt{cp2k-rs}
\end{minipage} \\
\midrule\noalign{}
\endfirsthead
\toprule\noalign{}
\begin{minipage}[b]{\linewidth}\raggedright
Libraries
\end{minipage} & \begin{minipage}[b]{\linewidth}\raggedright
Role in \texttt{cp2k-rs}
\end{minipage} \\
\midrule\noalign{}
\endhead
\bottomrule\noalign{}
\endlastfoot
OpenBLAS, FFTW (\citeproc{ref-frigoFFTW3}{Frigo \& Johnson, 2005}),
ScaLAPACK, DBCSR (\citeproc{ref-borstnikDBCSR2014}{Borštnik et al.,
2014}) & Numerical foundation \\
Libxc (\citeproc{ref-lehtolaLibxc2018}{Lehtola et al., 2018}), GauXC
(\citeproc{ref-williamsyoungGauXC2020}{Williams-Young et al., 2020}),
libvdwxc (\citeproc{ref-larsenLibvdwxc2017}{Larsen, Kuisma, et al.,
2017}) & Exchange--correlation functionals and quadrature \\
Libint2 (\citeproc{ref-valeevLibint2020}{Valeev, 2020}), DFT-D4
(\citeproc{ref-caldeweyherDFTD42019}{Caldeweyher et al., 2019}), LIBXS
with libxsmm (\citeproc{ref-heineckeLIBXSMM2016}{Heinecke et al., 2016})
& Two-electron integrals (Hartree--Fock exchange, hybrids), dispersion,
small-matrix kernels \\
ELPA (\citeproc{ref-marekELPA2014}{Marek et al., 2014}), COSMA
(\citeproc{ref-kwasniewskiCOSMA2019}{Kwasniewski et al., 2019}) &
Eigensolvers, communication-optimal multiplication \\
SIRIUS (\citeproc{ref-sirius}{Kozhevnikov et al., 2026}), tblite
(\citeproc{ref-bannwarthGFN2xTB2019}{Bannwarth et al., 2019}), GreenX
(\citeproc{ref-aziziGreenX2023}{Azizi et al., 2023}), libsmeagol
(\citeproc{ref-rochaSMEAGOL2006}{Rocha et al., 2006}), PLUMED
(\citeproc{ref-tribelloPLUMED2014}{Tribello et al., 2014}) & Plane-wave
DFT, GFN1/GFN2-xTB tight binding, minimax grids for low-scaling RPA and
\emph{GW}, Green's-function transport, enhanced sampling \\
libvori (\citeproc{ref-brehmLibvori2021}{Brehm \& Thomas, 2021}), TREXIO
(\citeproc{ref-posenitskiyTREXIO2023}{Posenitskiy et al., 2023}) &
Voronoi charge analysis, portable wavefunction export \\
\end{longtable}

\section{Example usage}\label{example-usage}

\begin{Shaded}
\begin{Highlighting}[]
\ImportTok{import}\NormalTok{ cp2k\_rs}
\ImportTok{from}\NormalTok{ ase.build }\ImportTok{import}\NormalTok{ molecule}
\ImportTok{from}\NormalTok{ ase.optimize }\ImportTok{import}\NormalTok{ BFGS}
\ImportTok{from}\NormalTok{ cp2k\_rs.ase }\ImportTok{import}\NormalTok{ CP2K}

\NormalTok{atoms }\OperatorTok{=}\NormalTok{ molecule(}\StringTok{"H2O"}\NormalTok{, vacuum}\OperatorTok{=}\FloatTok{4.0}\NormalTok{)}
\NormalTok{settings }\OperatorTok{=}\NormalTok{ cp2k\_rs.CP2KSettings(functional}\OperatorTok{=}\StringTok{"PBE"}\NormalTok{, cutoff}\OperatorTok{=}\FloatTok{400.0}\NormalTok{)}
\ControlFlowTok{with}\NormalTok{ CP2K(settings}\OperatorTok{=}\NormalTok{settings, nproc}\OperatorTok{=}\DecValTok{4}\NormalTok{) }\ImportTok{as}\NormalTok{ calc:  }\CommentTok{\# MPI worker}
\NormalTok{    atoms.calc }\OperatorTok{=}\NormalTok{ calc}
\NormalTok{    BFGS(atoms).run(fmax}\OperatorTok{=}\FloatTok{0.05}\NormalTok{)  }\CommentTok{\# reuses the force environment}

\NormalTok{cp2k\_rs.init\_cp2k(nproc}\OperatorTok{=}\DecValTok{4}\NormalTok{)}
\NormalTok{fe }\OperatorTok{=}\NormalTok{ cp2k\_rs.PyForceEnv(}\StringTok{"si\_kpoints.inp"}\NormalTok{, }\StringTok{"si.out"}\NormalTok{)  }\CommentTok{\# input with \&KPOINTS}
\NormalTok{fe.calc\_energy()}
\NormalTok{k }\OperatorTok{=}\NormalTok{ (}\FloatTok{0.25}\NormalTok{, }\FloatTok{0.25}\NormalTok{, }\FloatTok{0.0}\NormalTok{)                         }\CommentTok{\# any k{-}point, not only the SCF mesh}
\NormalTok{H, S }\OperatorTok{=}\NormalTok{ (fe.kpoint\_matrix\_at(k, which}\OperatorTok{=}\NormalTok{w) }\ControlFlowTok{for}\NormalTok{ w }\KeywordTok{in}\NormalTok{ (}\DecValTok{1}\NormalTok{, }\DecValTok{2}\NormalTok{))  }\CommentTok{\# (re, im) of H(k), S(k)}
\NormalTok{bands }\OperatorTok{=}\NormalTok{ fe.kpoint\_nonscf\_eigenvalues([k])     }\CommentTok{\# Hartree}
\NormalTok{grid, rho }\OperatorTok{=}\NormalTok{ fe.get\_electron\_density()         }\CommentTok{\# on CP2K\textquotesingle{}s real{-}space grid}
\NormalTok{cp2k\_rs.finalize\_cp2k()}
\end{Highlighting}
\end{Shaded}

\section{Research impact statement}\label{research-impact-statement}

\texttt{cp2k-rs} is in production use for the active learning of
machine-learned interatomic potentials in our group. Within
\texttt{fastatomstruct}
(\citeproc{ref-holleFastatomstructHighPerformanceLibrary2025}{Holle et
al., 2025}), which depends on the published \texttt{cp2k-rs} crate,
molecular dynamics with a committee of MACE potentials
(\citeproc{ref-batatiaMACE2022}{Batatia et al., 2022}) runs on GPUs
while the CP2K reference calculations for new training configurations
are dispatched to CPU nodes through the \texttt{cp2k-rs} worker. Both
packages are distributed through PyPI and crates.io, with online
documentation, ten tutorials, and continuous integration that builds
every worker variant and tests the CPU workers.

\section{AI usage disclosure}\label{ai-usage-disclosure}

Generative AI tools (Claude, Anthropic) assisted with parts of the
implementation, refactoring, code review and documentation of
\texttt{cp2k-rs}, and with drafting, editing and cross-checking this
manuscript. The authors reviewed, tested and validated all code, checked
every statement of the manuscript against the code and the test results,
and take full responsibility for the content.

\section{Acknowledgements}\label{acknowledgements}

We thank the CP2K developer community, and Ole Schütt in particular for
helpful discussions. Calculations (or parts of them) for this
publication were performed on the HPC cluster PALMA II of the University
of Münster, subsidised by the DFG (INST 211/667-1).

\section*{References}\label{references}
\addcontentsline{toc}{section}{References}

\protect\phantomsection\label{refs}

\end{document}